\documentclass[aps,prl,superscriptaddress,twocolumn]{revtex4-2}
\usepackage{graphicx} 
\usepackage{subfigure}
\usepackage{multirow}
\usepackage{xspace}
\usepackage{fancyhdr}
\usepackage{amsmath,amssymb}
\usepackage{xcolor}
\usepackage{lineno}

\newcommand{\tn}{$T_N$\xspace}
\newcommand{\microm}{$\mu$m\xspace}
\newcommand{\microjc}{$\mu$J/cm$^2$\xspace}

\newcommand{\mv}{MV/cm\xspace}
\newcommand{\dtheta}{$\Delta \theta$\xspace}
\newcommand{\neel}{N\'eel\xspace}

\newcommand{\sro}{Sr$_2$IrO$_4$\xspace}

\begin{document}

\title{Terahertz-driven Coherent Magnon Dynamics in a Spin-orbit Coupled Antiferromagnet Sr$_2$IrO$_4$}

\author{Kwangrae~Kim}
\altaffiliation{These authors contributed equally to this work.}
\affiliation{Center for Quantum Phenomena, Department of Physics, New York University, New York, New York 10003, USA}
\affiliation{Department of Physics, Pohang University of Science and Technology, Pohang 37673, South Korea}
\author{Yuichi~Saito}
\altaffiliation{These authors contributed equally to this work.}
\affiliation{Center for Quantum Phenomena, Department of Physics, New York University, New York, New York 10003, USA}
\author{Rishi~Bhandia}
\affiliation{Center for Quantum Phenomena, Department of Physics, New York University, New York, New York 10003, USA}
\author{Jihoon~Seol}
\affiliation{Department of Physics, Pohang University of Science and Technology, Pohang 37673, South Korea}
\author{B.~J.~Kim}
\email{bjkim6@kaist.ac.kr}
\affiliation{Department of Physics, Pohang University of Science and Technology, Pohang 37673, South Korea}
\affiliation{Department of Physics, Korea Advanced Institute of Science and Technology (KAIST), Daejeon 34141, South Korea}
\author{Kota~Katsumi}
\email{kota.katsumi@nyu.edu}
\affiliation{Center for Quantum Phenomena, Department of Physics, New York University, New York, New York 10003, USA}

\begin{abstract}

Ultrafast manipulation of magnetic order is a central goal in nonequilibrium quantum materials research. Here, we investigate the spin dynamics of the spin-orbit-coupled antiferromagnetic Mott insulator \sro driven by an intense single-cycle terahertz (THz) pulse. Below the \neel temperature, we identify a coherent magnon oscillation after the THz excitation. The magnon amplitude scales quadratically with the THz electric-field strength, indicating excitation through the impulsive stimulated Raman process which is enhanced by the large spin-orbit coupling in \sro. Remarkably, the THz-driven magnon amplitude is substantially larger than those previously reported using near-infrared or mid-infrared excitations. This enhancement highlights the advantage of THz driving, which couples efficiently to the spin system while minimizing excess photocarrier generation that can disrupt magnon coherence. Our results establish intense THz pulses as an efficient route to coherently excite collective spin dynamics in \sro, highlighting the key role of spin–orbit coupling in this process.

\end{abstract}

\maketitle
\section{Introduction}
Future information technologies, including ultrafast data storage, spintronics, magnonics, and quantum information processing, require efficient control of magnetic order on ultrafast timescales. Antiferromagnetic materials are particularly promising because their collective spin excitations naturally occur at terahertz (THz) frequencies, offering the potential for magnetic operation on picosecond timescales. However, their nearly vanishing net magnetization and the weak magnetic-dipole coupling to electromagnetic fields make the efficient excitation and control of these modes challenging \cite{RevModPhys.90.015005,nvemec2018antiferromagnetic}.

Intense THz pulses offer a natural means of addressing this challenge because their frequencies match the intrinsic energy scales of collective spin excitations. In contrast to visible and near-infrared excitations, THz fields can drive low-energy magnetic modes without depositing excess electronic energy. The magnetic-field component of a THz pulse can directly excite coherent magnons via the Zeeman interaction \cite{kampfrath2011coherent}. However, this magnetic-dipole coupling is typically weak, and nonlinear magneto-optical coupling has been explored. For instance, the THz nonlinear magnon excitations were demonstrated in various magnetic systems through the crystal field transition \cite{Baierl2016NaturePhotonics, Schlauderer2019Nature}, phonon-magnon coupling \cite{Nova2017NaturePhysics,Afanasiev2021NatureMaterials}, and the inverse Cotton Mouton effect \cite{Mashkovich2019PhysicalReviewLetters, Blank2023PRB}. Recent development of THz antenna structures also showed the nonlinear regime of Zeeman interaction \cite{zhang2023generation,zhang2025spin}.

These findings suggest that correlated magnets with strong spin-orbit coupling provide particularly favorable platforms for light-driven spin control, because their magnetic properties arise from the intimate coupling among spin, orbital, and electronic degrees of freedom. Iridates are representative examples as the spin-orbit coupling of their $5d$ electrons is substantially stronger than that of $3d$ electrons. Consequently, spin-orbit coupling and the on-site Coulomb interaction occur on comparable energy scales and jointly determine their electronic and magnetic properties \cite{Bertinshaw2019AnnualReviewofCondensedMatterPhysics,Lu2020AdvancedMaterials}. Among them, \sro is a prototypical spin-orbit-coupled Mott insulator where the Ir 5$d$ electrons form effective $J_{\mathrm{eff}}=1/2$ pseudospins \cite{Kim2008PhysicalReviewLetters,Kim2009Science}. Below the \neel temperature \tn~=~230~K, these pseudospins develop a canted antiferromagnetic order, giving rise to weak ferromagnetic moments within the IrO$_2$ planes. The material also hosts a low-energy magnon mode in the THz frequency range \cite{Gim2016PhysicalReviewB,Kim2024Nature}. The coexistence of strong spin-orbit coupling, canted antiferromagnetic order, and a THz-frequency magnon has attracted considerable interest in exploring the light-driven electronic and magnetic dynamics of \sro out of equilibrium, both experimentally \cite{Dean2016NatureMaterials,li2016strong,Krupin_2016,de2022decoupling,Mehio2023NaturePhysics,choi2024light,zhang2024nonresonant} and theoretically \cite{Seifert2019PhysicalReviewB}. Nevertheless, its nonequilibrium dynamics of \sro under THz excitation remains entirely unexplored.

In this Letter, we investigated the nonequilibrium spin dynamics of \sro driven by an intense broad-band THz pulse. Below the \neel temperature at 6~K, we observed a coherent magnon oscillation at 0.52~THz persisting after the THz excitation. Its amplitude scales quadratically with the THz electric-field ($E$-field) strength, indicating excitation via the impulsive stimulated Raman scattering (ISRS). In this process, pairs of frequency components within the broadband THz pulse generate a driving force oscillating at their difference frequency, resonant with the magnon mode \cite{Gridnev2008PRB,Juraschek2020}. In the magneto-optical picture, this excitation mechanism can be described in terms of the inverse Cotton–Mouton effect \cite{Kalashnikova2007PhysicalReviewLetters,Kalashnikova2008PhysicalReviewB,Tzschaschel2017,Satoh2017,Mashkovich2019PhysicalReviewLetters,Blank2023PRB}. Remarkably, the THz-driven magnon amplitude in \sro is substantially larger than that reported previously under near- or mid-infrared excitation \cite{zhang2024nonresonant,de2022decoupling}, highlighting the advantage of driving the spin system with THz pulses while minimizing excess photocarrier generation. Furthermore, while magnon excitation via the THz-driven inverse Cotton–Mouton effect has been reported in other magnetic materials, their frequencies have so far been limited to the GHz regime \cite{Mashkovich2019PhysicalReviewLetters,Blank2023PRB}, making \sro particularly attractive for extending this mechanism into the sub-THz regime.  Our findings demonstrate that intense THz pulses provide an efficient means of coherently manipulating magnetic order in spin-orbit-coupled antiferromagnets.

\begin{figure}[t]
	\centering
	\includegraphics[width=\columnwidth]{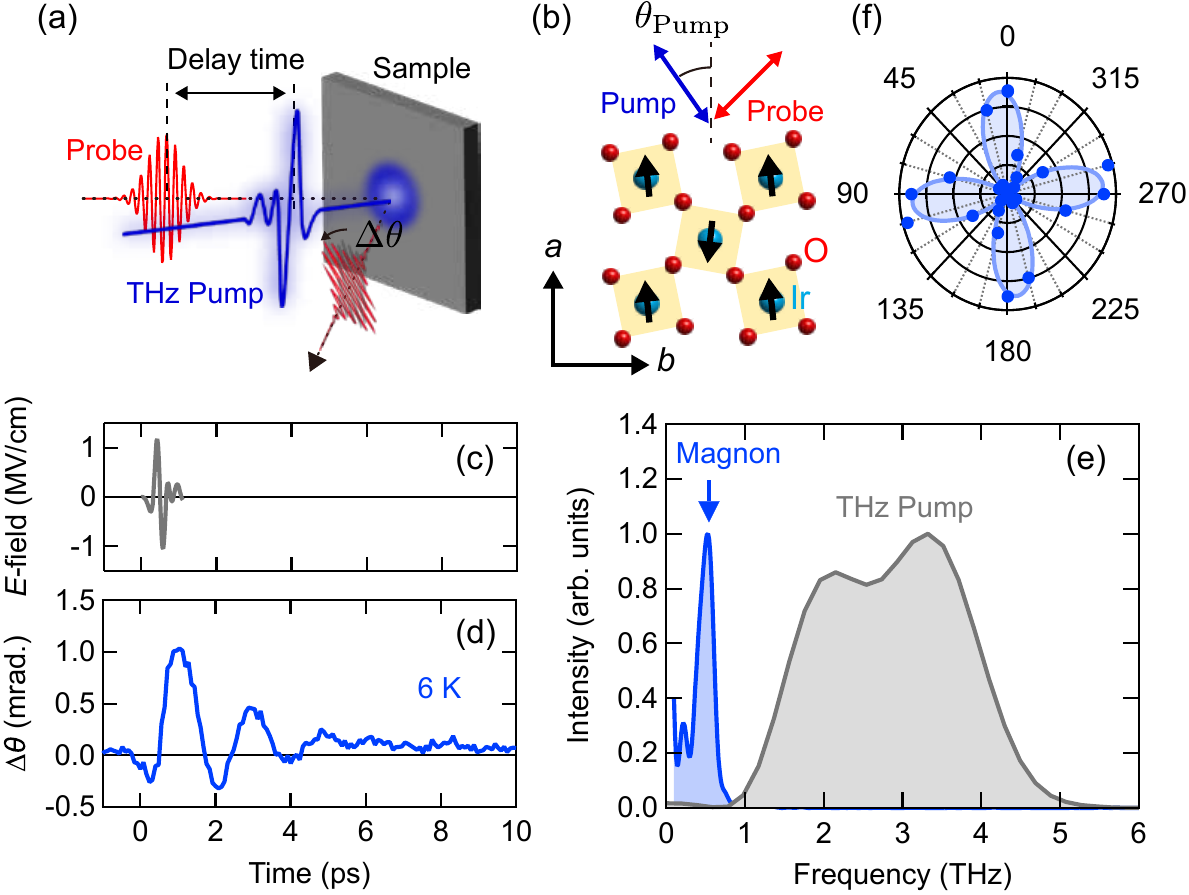}
	\caption{(a) Schematic illustration of the THz pump-optical Kerr rotation spectroscopy. The probe polarization rotation ($\Delta \theta$) was measured as a function of delay time. (b) A schematic IrO$_2$ plane, on which the pump $\theta_{\text{Pump}}$ and probe polarization angles are defined relative to the sample $a$-axis. (c) Time trace of the THz pump $E$-field. (d) Time evolution of the THz-induced Kerr rotation $\Delta \theta$ measured at 6~K. (e) FFT spectra of $\Delta \theta$ (blue) and the THz waveform (gray). (f) The maximum value of $\Delta \theta$ as a function of the pump polarization angle $\theta_{\text{Pump}}$. The probe polarization is fixed at $45^\circ$.}
	\label{fig1}
\end{figure}

\section{Method}
A \sro single crystal with a thickness of 10~\microm was grown on a SrTiO$_3$ substrate by aerosol-assisted chemical vapor deposition. The \neel temperature was evaluated as \tn = 230~K by static MOKE measurements \cite{Kim2024Nature}. The slight canting of the antiferromagnetically aligned moments gives rise to a small weak-ferromagnetic moment along the $b$-axis within each IrO$_2$ layer. In the zero-field ground state, these moments are stacked antiferromagnetically along the $c$-axis, resulting in no net macroscopic magnetization.

We performed THz pump-optical Kerr rotation probe spectroscopy in \sro, as schematically illustrated in Fig.~1(a). The pump and probe polarization angles are measured from the $a$-axis of the IrO$_2$ plane, as shown in Fig.~1(b). We generated the THz pump pulse using a nonlinear optical crystal 4-$N$,$N$-dimethylamino-4$^\prime$-$N^\prime$-methyl-stilbazolium 2,4,6-trimethylbenzenesulfonate (DSTMS) pumped by a 1500~nm pulse \cite{jazbinsek2019organic}. The THz waveform is shown in Fig.~1(c), which was measured by electro-optic sampling using a 50-\microm-thick GaP crystal. The THz-induced magneto-optical Kerr effect (MOKE) of \sro was probed using 800-nm pulses with a duration of 50~fs. The reflected probe pulse was sent to the half wave plate and separated into horizontal ($I_x$) and vertical ($I_y$) polarizations by a Wollaston prism, and then the intensity difference $\Delta I = I_x - I_y$ was monitored by a balanced detector. The MOKE angle was evaluated as $\Delta \theta \approx \Delta I/2(I_x+I_y)$. In most measurements, the polarization angles of the THz pump and optical probe were set to $0^\circ$ and $45^\circ$, respectively, relative to the sample $a$ axis. Both the pump and probe beams are incident normal to the $ab$-plane.

\section{Results}
We present the THz-induced MOKE signal \dtheta of \sro at 6~K in Fig.~1(d). It exhibits a clear oscillation following the THz excitation. Figure~1(e) shows the fast Fourier transform (FFT) spectra of \dtheta and the THz pump $E$-field. The MOKE signal displays a peak at 0.52~THz, in good agreement with the single magnon of \sro reported in previous experiments such as Raman scattering \cite{Gim2016PhysicalReviewB,Kim2024Nature} and optical pump-probe spectroscopy \cite{zhang2024nonresonant,de2022decoupling}. The pump-polarization dependence of \dtheta shows four-fold symmetry, presented in Fig.~1(f). This agrees well with the $B_{2g}$ symmetry of the single magnon at $(\pi,\pi)$ in momentum space identified in the previous Raman and X-ray scattering measurements \cite{Kim2024Nature,Kim2012PhysicalReviewLetters}. In addition, the THz pump spectra does not contain the spectral component around the magnon frequency. These findings indicates that the THz pumping drives the magnon mode via the impulsive Raman process, where the two frequency components in the THz spectrum generates a difference frequency component at the magnon frequency. We will discuss the mechanism of the magnon generation in more details in the Discussion section.

It is worth mentioning that the amplitude of \dtheta reaches as high as 1~mrad, which is much bigger than those induced by other pump wavelengths. In a previous study, the coherent magnon amplitude reached at most 0.05~mrad and was accompanied by a substantially larger incoherent decaying background under mid-infrared excitation at 9~\microm with a pump fluence of 920~\microjc \cite{zhang2024nonresonant}. Magnon oscillation with a similar amplitude is identified when the pump wavelength is at 1.3~\microm \cite{zhang2024nonresonant} and 1.4~\microm \cite{de2022decoupling}. In addition, when the pump and probe wavelengths are 800~nm and 400~nm, respectively, \dtheta shows only the incoherent decaying response without oscillatory behavior \cite{Afanasiev2019PhysicalReviewX}. In our THz-pump experiments, the maximum fluence is estimated as 176 \microjc for 1~\mv. Considering that the absorption is even smaller in the THz range \cite{Mehio2023NaturePhysics,Moon2009PhysicalReviewB}, these comparison clearly indicates the THz pulse can generate magnon in \sro more efficiently than higher photon energies. This efficient magnon generation by THz pumping can be attributed to the absence of substantial excess charge excitation, as evidenced by the lack of a long-lived decaying component in \dtheta beyond 6 ps. In contrast, mid- or near-infrared excitation generates a large population of charge excitations that persists for more than 10 ps \cite{Afanasiev2019PhysicalReviewX,de2022decoupling,zhang2024nonresonant}. These results establish THz excitation as a particularly effective route for selectively driving high-frequency spin dynamics with minimal electronic excitations.

\begin{figure}[t]
	\centering
	\includegraphics[width=\columnwidth]{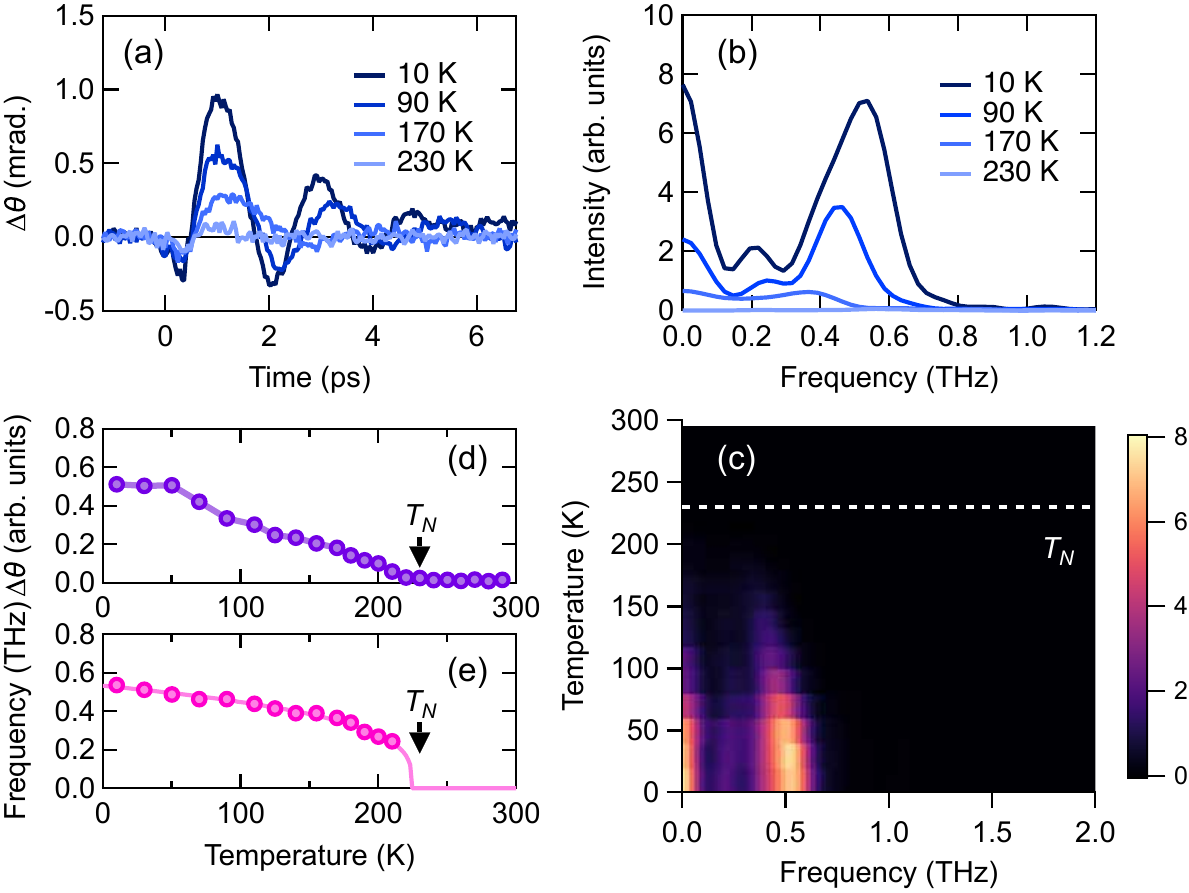}
	\caption{(a) THz-induced MOKE signal \dtheta at selected temperatures. (b) The FFT spectra of (a). (c) The temperature dependence of the FFT spectra. The horizontal dashed line indicates the \neel temperature \tn~=~230~K. (d) Amplitude and (e) frequency of the FFT peak as a function of temperature.}
	\label{fig2}
\end{figure}

To gain insight into the magnon dynamics, we show the time-domain traces and FFT spectra of \dtheta at selected temperatures in Figs.~2(a) and 2(b), respectively. With increasing temperature, the magnon peak redshifts and decreases in amplitude. The full temperature dependence of these features is summarized in the color map in Fig.~2(c). The time-integrated amplitude of \dtheta from 0.4 to 1.8~ps is shown in Fig.~2(d) and vanishes above \tn. In Fig.~2(e), we plot the magnon frequency evaluated as the peak location in the FFT spectra, showing softening toward \tn. We fit the data with a power law scaling function $(1-T/T_N)^{2\beta}$. The fitting yields $\beta = 0.15$, and the resulting curve is displayed in Fig.~2(e). This temperature dependence is reasonably consistent with the two-dimensional anisotropic Heisenberg model, which predicts $\beta = 0.125$ \cite{Binder1976,zhang2024nonresonant}, suggesting that the magnetic transition is governed by two-dimensional spin correlations with finite magnetic anisotropy.

To understand the mechanism underlying the THz-driven magnon excitation, we measured the THz-induced MOKE signal at different THz $E$-field strengths up to 1.3~\mv, as presented in Fig.~3(a). Figure~3(b) shows the amplitude of the FFT peak (the squared root of the intensity in (a)). The magnon amplitude follows the square of the THz $E$-field up to 0.6~\mv, consistent with the ISRS process. The saturation behavior at higher field strengths is discussed later. We evaluated the peak linewidth $\gamma$ and frequency $\omega_0$ by fitting the FFT spectra with a Lorentizan,
\begin{align}
    I(\omega) = \frac{A\gamma^2}{(\omega-\omega_0)^2 + \gamma^2}.
\end{align}
The fitted parameters $\gamma$ and $\omega_0$ are summarized in Figs.~3(c) and (d), respectively. With increasing THz $E$-field strength, the linewidth $\gamma$ broadens and the center frequency $\omega_0$ redshifts, consistent with a transient reduction in the antiferromagnetic order parameter.

\begin{figure}[t]
	\centering
	\includegraphics[width=\columnwidth]{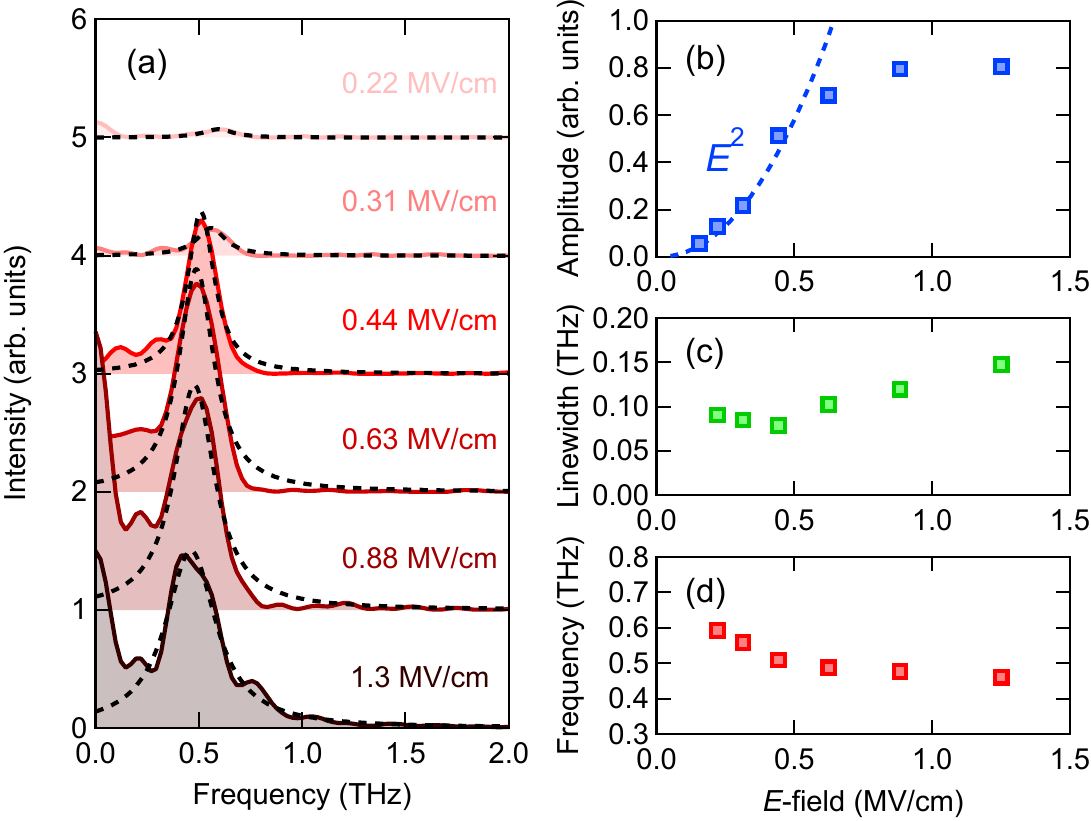}
	\caption{(a) FFT spectra of $\Delta\theta$ measured at 6~K for different THz $E$-field strengths. The black dashed curves show Lorentzian fits to the data. (b) Amplitude, (c) linewidth, and (d) frequency of the FFT peak as a function of the THz $E$-field strength.}
	\label{fig3}
\end{figure}

\section{Discussions}
Now, we consider the origin of the efficient THz-driven magnon excitation via the ISRS process. One possible contribution is the generation of electronic excitations by THz-induced Zener tunneling \cite{Oka2012PRB,andrei2026subgap}. Such a nonperturbative process can occur even though the THz photon energy is far below the Mott gap of \sro (approximately 0.1 eV) \cite{Moon2009PhysicalReviewB,Kim2008PhysicalReviewLetters}. In that case, the carrier density follows $n\propto E^2\exp(-\pi E_{th}/E)$, where $E_{th}$ is a threshold field strength and given by $E_{th} \approx \Delta/2ea$ \cite{Oka2012PRB,andrei2026subgap}. Here, $a$ is the lattice constant, $e$ is the elementary charge, and $\Delta$ is the Mott gap energy. However, this process unlikely explains the magnon generation because the magnon amplitude in Fig.~3(b) saturates above 0.6~\mv. Instead, such photocarrier excitations can deplete the magnon coherence, as discussed in the near-infrared photoexcitations \cite{Afanasiev2019PhysicalReviewX,zhang2024nonresonant}. In the case of \sro, $a = 5.5$~\AA~\cite{Crawford1994} and $\Delta = 0.1$ eV \cite{Kim2008PhysicalReviewLetters, Choi2024ProceedingsoftheNationalAcademyofSciences}, and the threshold field strength is estimated as $E_{th} \approx$ 0.91~\mv. This value qualitatively agrees with the onset of saturation in Fig.~3(b). While such nonequilibrium carrier population is rarely considered in the coherent magnon driving, our results combined with the previous studies using higher photon energies clearly indicate its importance. In the case of the mid-infrared excitation, the Zenner tunneling would be more efficient, but the absence of saturated behavior is not consistent with the picture above and calls for another mechanism such as parametric generation of magnons at $(\pi,\pi)$ by creating a pair of magnons with equal and opposite momenta ~\cite{zhang2024nonresonant}. We note that this process is very unlikely in our case of THz driving because the magnon energy at $(\pi/2, \pi/2)$ and $(3\pi/2, 3\pi/2)$ is approximately 25~THz (100~meV) \cite{Kim2012PhysicalReviewLetters}, much higher than the central frequency of our THz pump around 3~THz (Fig.~1(d)).

Given that real electronic excitations are strongly suppressed for photon energies well below the Mott gap, the THz $E$-field can instead couple to magnetic excitations through virtual electronic processes \cite{shastry1990,ko2021,yang2021}. Such processes provide a microscopic basis for impulsive stimulated Raman scattering (ISRS) in Mott insulators \cite{Shen1966,Gridnev2008PRB}. In conventional Mott insulators, exchange-mediated Raman scattering predominantly excites two-magnon states \cite{fleury1968,shastry1990}. In contrast, the strong spin–orbit coupling in \sro entangles the spin and orbital degrees of freedom, while Hund's coupling gives rise to anisotropic magnetic interactions within the $J_\mathrm{eff}=1/2$ manifold \cite{Jackeli2009PhysicalReviewLetters}. This interplay can enable a substantial single-magnon Raman coupling, as suggested by microscopic theories of magnetic Raman scattering in spin–orbit-coupled Mott insulators \cite{yang2021}. Moreover, the low photon energies of the THz pump suppress excitation of the two-magnon continuum, further favoring the single-magnon response. These considerations provide a natural explanation for the efficient THz-driven magnon excitation in \sro, which can be phenomenologically described by the inverse Cotton–Mouton effect \cite{Mashkovich2019PhysicalReviewLetters,Blank2023PRB}.

We note that magnon excitation through an ISRS process driven by THz fields remains largely unexplored, although analogous processes have been widely used to excite phonons \cite{Maehrlein2017PRL,nicoletti2016nonlinear,Subedi2021}, amplitude modes in superconductors \cite{Shimano2020AnnualReviewofCondensedMatterPhysics}, and charge-density-wave materials \cite{Yoshikawa2021NaturePhysics,Mankowsky2017PhysicalReviewLettersa}. THz-driven magnon excitation through this mechanism has previously been demonstrated in the canted antiferromagnet FeBO$_3$ \cite{Mashkovich2019PhysicalReviewLetters} and the ferrimagnet Tm$_3$Fe$_5$O$_{12}$ \cite{Blank2023PRB}, in both cases at frequencies of approximately 20~GHz. The broad bandwidth of our THz pulse enables the excitation of a 0.52-THz magnon in \sro, which, to the best of our knowledge, is the highest-frequency magnon directly excited by THz $E$-fields via stimulated Raman scattering. This result extends Raman-based magnon excitation into the sub-THz regime and opens a route toward nonlinear control of high-frequency spin dynamics.

\section{Conclusion}
In summary, we performed THz pump-optical Kerr rotation spectroscopy to investigate the nonequilibrium magnon dynamics of spin-orbit coupled antiferromagnet \sro. The single magnon mode was observed via THz-driven ISRS process, and much larger than the ones driven by other photon energies. The strong spin–orbit coupling in \sro couples the orbital and spin degrees of freedom, enhancing the ISRS excitation of the single magnon at $(\pi,\pi)$. In addition, the sub-gap THz excitation minimizes direct photo carrier generation and thus reduces perturbations to the magnetic order that would otherwise dephase the coherent magnon. These effects enable substantially more efficient coherent magnon generation by THz driving than excitation at higher photon energies, opening new avenues for the ultrafast manipulation of magnetic order in a broad class of spin–orbit-coupled magnets.

\section{Acknowledgment}
We thank Branislav Nikolic for fruitful discussions. This work was supported by U.S. National Science Foundation (DMR-2442520) and National Research Foundation (NRF) of Korea through the SRC (No. 2018R1A5A6075964).

\bibliography{Sr2IrO4,Higgs,Cavalleri,Kimel}

@Article{Nova2017NaturePhysics,
  author   = {Nova, T. F. and Cartella, A. and Cantaluppi, A. and Först, M. and Bossini, D. and Mikhaylovskiy, R. V. and Kimel, A. V. and Merlin, R. and Cavalleri, A.},
  journal  = {Nature Physics},
  title    = {An effective magnetic field from optically driven phonons},
  year     = {2017},
  issn     = {1745-2481},
  number   = {2},
  pages    = {132–136},
  volume   = {13},
  doi      = {10.1038/nphys3925},
  type     = {Journal Article},
  url      = {https://doi.org/10.1038/nphys3925},
}

@Article{Mankowsky2017PhysicalReviewLettersa,
  author  = {Mankowsky, R. and Liu, B. and Rajasekaran, S. and Liu, H. Y and Mou, D. and Zhou, X. J and Merlin, R. and Först, M. and Cavalleri, A.},
  journal = {Phys. Rev. Lett.},
  title   = {Dynamical Stability Limit for the Charge Density Wave in ${\mathrm{K}}_{0.3}{\mathrm{MoO}}_{3}$},
  year    = {2017},
  number  = {11},
  pages   = {116402},
  volume  = {118},
  doi     = {10.1103/PhysRevLett.118.116402},
  type    = {Journal Article},
  url     = {https://link.aps.org/doi/10.1103/PhysRevLett.118.116402},
}

@Article{Yoshikawa2021NaturePhysics,
  author  = {Yoshikawa, Naotaka and Suganuma, Hiroki and Matsuoka, Hideki and Tanaka, Yuki and Hemme, Pierre and Cazayous, Maximilien and Gallais, Yann and Nakano, Masaki and Iwasa, Yoshihiro and Shimano, Ryo},
  journal = {Nat. Phys.},
  title   = {Ultrafast switching to an insulating-like metastable state by amplitudon excitation of a charge density wave},
  year    = {2021},
  issn    = {1745-2473
1745-2481},
  number  = {8},
  pages   = {909–914},
  volume  = {17},
  doi     = {10.1038/s41567-021-01267-3},
  type    = {Journal Article},
}

@Article{Shimano2020AnnualReviewofCondensedMatterPhysics,
  author   = {Shimano, Ryo and Tsuji, N.},
  journal  = {Annual Review of Condensed Matter Physics},
  title    = {Higgs Mode in Superconductors},
  year     = {2020},
  number   = {1},
  pages    = {103–103},
  volume   = {11},
  doi      = {10.1146/annurev-conmatphys-031119-050813},
  type     = {Journal Article},
  url      = {https://www.annualreviews.org/doi/10.1146/annurev-conmatphys-031119-050813},
}

@Article{Afanasiev2021NatureMaterials,
  author   = {Afanasiev, D. and Hortensius, J. R. and Ivanov, B. A. and Sasani, A. and Bousquet, E. and Blanter, Y. M. and Mikhaylovskiy, R. V. and Kimel, A. V. and Caviglia, A. D.},
  journal  = {Nat. Mater.},
  title    = {Ultrafast control of magnetic interactions via light-driven phonons},
  year     = {2021},
  issn     = {1476-4660},
  number   = {5},
  pages    = {607–611},
  volume   = {20},
  doi      = {10.1038/s41563-021-00922-7},
  type     = {Journal Article},
  url      = {https://doi.org/10.1038/s41563-021-00922-7},
}

@Article{Schlauderer2019Nature,
  author   = {Schlauderer, S. and Lange, C. and Baierl, S. and Ebnet, T. and Schmid, C. P. and Valovcin, D. C. and Zvezdin, A. K. and Kimel, A. V. and Mikhaylovskiy, R. V. and Huber, R.},
  journal  = {Nature},
  title    = {Temporal and spectral fingerprints of ultrafast all-coherent spin switching},
  year     = {2019},
  issn     = {1476-4687},
  number   = {7756},
  pages    = {383–387},
  volume   = {569},
  doi      = {10.1038/s41586-019-1174-7},
  type     = {Journal Article},
  url      = {https://doi.org/10.1038/s41586-019-1174-7},
}

@Article{Mashkovich2019PhysicalReviewLetters,
  author  = {Mashkovich, E. A and Grishunin, K. A and Mikhaylovskiy, R. V and Zvezdin, A. K and Pisarev, R. V and Strugatsky, M. B and Christianen, P. C M and Rasing, Th and Kimel, A. V},
  journal = {Phys. Rev. Lett.},
  title   = {Terahertz Optomagnetism: Nonlinear THz Excitation of GHz Spin Waves in Antiferromagnetic ${\mathrm{FeBO}}_{3}$},
  year    = {2019},
  number  = {15},
  pages   = {157202},
  volume  = {123},
  doi     = {10.1103/PhysRevLett.123.157202},
  type    = {Journal Article},
  url     = {https://link.aps.org/doi/10.1103/PhysRevLett.123.157202},
}

@Article{Baierl2016NaturePhotonics,
  author   = {Baierl, S. and Hohenleutner, M. and Kampfrath, T. and Zvezdin, A. K. and Kimel, A. V. and Huber, R. and Mikhaylovskiy, R. V.},
  journal  = {Nat. Photon.},
  title    = {Nonlinear spin control by terahertz-driven anisotropy fields},
  year     = {2016},
  issn     = {1749-4893},
  number   = {11},
  pages    = {715–718},
  volume   = {10},
  doi      = {10.1038/nphoton.2016.181},
  type     = {Journal Article},
  url      = {https://doi.org/10.1038/nphoton.2016.181},
}

@Article{Kalashnikova2008PhysicalReviewB,
  author  = {Kalashnikova, A. M. and Kimel, A. V. and Pisarev, R. V. and Gridnev, V. N. and Usachev, P. A. and Kirilyuk, A. and Rasing, Th},
  journal = {Phys. Rev. B},
  title   = {Impulsive excitation of coherent magnons and phonons by subpicosecond laser pulses in the weak ferromagnet ${\text{FeBO}}_{3}$},
  year    = {2008},
  number  = {10},
  pages   = {104301},
  volume  = {78},
  doi     = {10.1103/PhysRevB.78.104301},
  type    = {Journal Article},
  url     = {https://link.aps.org/doi/10.1103/PhysRevB.78.104301},
}

@Article{Kalashnikova2007PhysicalReviewLetters,
  author  = {Kalashnikova, A. M. and Kimel, A. V. and Pisarev, R. V. and Gridnev, V. N. and Kirilyuk, A. and Rasing, Th},
  journal = {Phys. Rev. Lett.},
  title   = {Impulsive Generation of Coherent Magnons by Linearly Polarized Light in the Easy-Plane Antiferromagnet ${\mathrm{FeBO}}_{3}$},
  year    = {2007},
  number  = {16},
  pages   = {167205},
  volume  = {99},
  doi     = {10.1103/PhysRevLett.99.167205},
  type    = {Journal Article},
  url     = {https://link.aps.org/doi/10.1103/PhysRevLett.99.167205},
}

@article{kampfrath2011coherent,
  title={Coherent terahertz control of antiferromagnetic spin waves},
  author={Kampfrath, Tobias and Sell, Alexander and Klatt, Gregor and Pashkin, Alexej and M{\"a}hrlein, Sebastian and Dekorsy, Thomas and Wolf, Martin and Fiebig, Manfred and Leitenstorfer, Alfred and Huber, Rupert},
  journal={Nat. Photon.},
  volume={5},
  number={1},
  pages={31--34},
  year={2011},
  publisher={Nature Publishing Group UK London}
}

@Article{Kim2024Nature,
  author   = {Kim, Hoon and Kim, Jin-Kwang and Kwon, Junyoung and Kim, Jimin and Kim, Hyun-Woo J. and Ha, Seunghyeok and Kim, Kwangrae and Lee, Wonjun and Kim, Jonghwan and Cho, Gil Young and Heo, Hyeokjun and Jang, Joonho and Sahle, C. J. and Longo, A. and Strempfer, J. and Fabbris, G. and Choi, Y. and Haskel, D. and Kim, Jungho and Kim, J. W. and Kim, B. J.},
  journal  = {Nature},
  title    = {Quantum spin nematic phase in a square-lattice iridate},
  year     = {2024},
  issn     = {1476-4687},
  number   = {7994},
  pages    = {264–269},
  volume   = {625},
  doi      = {10.1038/s41586-023-06829-4},
  type     = {Journal Article},
  url      = {https://doi.org/10.1038/s41586-023-06829-4},
}

@Article{Choi2024ProceedingsoftheNationalAcademyofSciences,
  author   = {Choi, Dongsung and Yue, Changming and Azoury, Doron and Porter, Zachary and Chen, Jiyu and Petocchi, Francesco and Baldini, Edoardo and Lv, Baiqing and Mogi, Masataka and Su, Yifan and Wilson, Stephen D. and Eckstein, Martin and Werner, Philipp and Gedik, Nuh},
  journal  = {Proceedings of the National Academy of Sciences},
  title    = {Light-induced insulator–metal transition in Sr2IrO4 reveals the nature of the insulating ground state},
  year     = {2024},
  number   = {29},
  pages    = {e2323013121},
  volume   = {121},
  doi      = {10.1073/pnas.2323013121},
  type     = {Journal Article},
  url      = {https://doi.org/10.1073/pnas.2323013121},
}

@Article{Mehio2023NaturePhysics,
  author   = {Mehio, Omar and Li, Xinwei and Ning, Honglie and Lenarčič, Zala and Han, Yuchen and Buchhold, Michael and Porter, Zach and Laurita, Nicholas J. and Wilson, Stephen D. and Hsieh, David},
  journal  = {Nat. Phys.},
  title    = {A Hubbard exciton fluid in a photo-doped antiferromagnetic Mott insulator},
  year     = {2023},
  issn     = {1745-2481},
  number   = {12},
  pages    = {1876–1882},
  volume   = {19},
  doi      = {10.1038/s41567-023-02204-2},
  type     = {Journal Article},
  url      = {https://doi.org/10.1038/s41567-023-02204-2},
}

@Article{Lu2020AdvancedMaterials,
  author   = {Lu, Chengliang and Liu, Jun-Ming},
  journal  = {Adv. Mater.},
  title    = {The Jeff = 1/2 Antiferromagnet Sr2IrO4: A Golden Avenue toward New Physics and Functions},
  year     = {2020},
  issn     = {0935-9648},
  number   = {27},
  pages    = {1904508},
  volume   = {32},
  doi      = {https://doi.org/10.1002/adma.201904508},
  type     = {Journal Article},
  url      = {https://doi.org/10.1002/adma.201904508},
}

@Article{Seifert2019PhysicalReviewB,
  author  = {Seifert, Urban F. P. and Balents, Leon},
  journal = {Phys. Rev. B},
  title   = {Optical excitation of magnons in an easy-plane antiferromagnet: Application to ${\mathrm{Sr}}_{2}{\mathrm{IrO}}_{4}$},
  year    = {2019},
  number  = {12},
  pages   = {125161},
  volume  = {100},
  doi     = {10.1103/PhysRevB.100.125161},
  type    = {Journal Article},
  url     = {https://link.aps.org/doi/10.1103/PhysRevB.100.125161},
}

@Article{Bertinshaw2019AnnualReviewofCondensedMatterPhysics,
  author   = {Bertinshaw, Joel and Kim, Y.K. and Khaliullin, Giniyat and Kim, B.J.},
  journal  = {Annual Review of Condensed Matter Physics},
  title    = {Square Lattice Iridates},
  year     = {2019},
  issn     = {1947-5462},
  number   = {Volume 10, 2019},
  pages    = {315–336},
  volume   = {10},
  doi      = {https://doi.org/10.1146/annurev-conmatphys-031218-013113},
  type     = {Journal Article},
  url      = {https://www.annualreviews.org/content/journals/10.1146/annurev-conmatphys-031218-013113},
}

@Article{Afanasiev2019PhysicalReviewX,
  author  = {Afanasiev, D. and Gatilova, A. and Groenendijk, D. J and Ivanov, B. A and Gibert, M. and Gariglio, S. and Mentink, J. and Li, J. and Dasari, N. and Eckstein, M. and Rasing, Th and Caviglia, A. D and Kimel, A. V},
  journal = {Phys. Rev. X},
  title   = {Ultrafast Spin Dynamics in Photodoped Spin-Orbit Mott Insulator ${\mathrm{Sr}}_{2}{\mathrm{IrO}}_{4}$},
  year    = {2019},
  number  = {2},
  pages   = {021020},
  volume  = {9},
  doi     = {10.1103/PhysRevX.9.021020},
  type    = {Journal Article},
  url     = {https://link.aps.org/doi/10.1103/PhysRevX.9.021020},
}

@Article{Gim2016PhysicalReviewB,
  author  = {Gim, Y. and Sethi, A. and Zhao, Q. and Mitchell, J. F. and Cao, G. and Cooper, S. L.},
  journal = {Phys. Rev. B},
  title   = {Isotropic and anisotropic regimes of the field-dependent spin dynamics in ${\mathrm{Sr}}_{2}{\mathrm{IrO}}_{4}$: Raman scattering studies},
  year    = {2016},
  number  = {2},
  pages   = {024405},
  volume  = {93},
  doi     = {10.1103/PhysRevB.93.024405},
  type    = {Journal Article},
  url     = {https://link.aps.org/doi/10.1103/PhysRevB.93.024405},
}

@Article{Dean2016NatureMaterials,
  author   = {Dean, M. P. M. and Cao, Y. and Liu, X. and Wall, S. and Zhu, D. and Mankowsky, R. and Thampy, V. and Chen, X. M. and Vale, J. G. and Casa, D. and Kim, Jungho and Said, A. H. and Juhas, P. and Alonso-Mori, R. and Glownia, J. M. and Robert, A. and Robinson, J. and Sikorski, M. and Song, S. and Kozina, M. and Lemke, H. and Patthey, L. and Owada, S. and Katayama, T. and Yabashi, M. and Tanaka, Yoshikazu and Togashi, T. and Liu, J. and Rayan Serrao, C. and Kim, B. J. and Huber, L. and Chang, C. L. and McMorrow, D. F. and Först, M. and Hill, J. P.},
  journal  = {Nat. Mater.},
  title    = {Ultrafast energy- and momentum-resolved dynamics of magnetic correlations in the photo-doped Mott insulator Sr2IrO4},
  year     = {2016},
  issn     = {1476-4660},
  number   = {6},
  pages    = {601–605},
  volume   = {15},
  doi      = {10.1038/nmat4641},
  type     = {Journal Article},
  url      = {https://doi.org/10.1038/nmat4641},
}

@Article{Kim2012PhysicalReviewLetters,
  author  = {Kim, Jungho and Casa, D. and Upton, M. H. and Gog, T. and Kim, Young-June and Mitchell, J. F. and van Veenendaal, M. and Daghofer, M. and van den Brink, J. and Khaliullin, G. and Kim, B. J.},
  journal = {Phys. Rev. Lett.},
  title   = {Magnetic Excitation Spectra of ${\mathrm{Sr}}_{2}{\mathrm{IrO}}_{4}$ Probed by Resonant Inelastic X-Ray Scattering: Establishing Links to Cuprate Superconductors},
  year    = {2012},
  number  = {17},
  pages   = {177003},
  volume  = {108},
  doi     = {10.1103/PhysRevLett.108.177003},
  type    = {Journal Article},
  url     = {https://link.aps.org/doi/10.1103/PhysRevLett.108.177003},
}

@Article{Moon2009PhysicalReviewB,
  author  = {Moon, S. J. and Jin, Hosub and Choi, W. S. and Lee, J. S. and Seo, S. S. A. and Yu, J. and Cao, G. and Noh, T. W. and Lee, Y. S.},
  journal = {Phys. Rev. B},
  title   = {Temperature dependence of the electronic structure of the ${J}_{\text{eff}}=\frac{1}{2}$ Mott insulator ${\text{Sr}}_{2}{\text{IrO}}_{4}$ studied by optical spectroscopy},
  year    = {2009},
  number  = {19},
  pages   = {195110},
  volume  = {80},
  doi     = {10.1103/PhysRevB.80.195110},
  type    = {Journal Article},
  url     = {https://link.aps.org/doi/10.1103/PhysRevB.80.195110},
}

@Article{Kim2009Science,
  author   = {Kim, B. J. and Ohsumi, H. and Komesu, T. and Sakai, S. and Morita, T. and Takagi, H. and Arima, T.},
  journal  = {Science},
  title    = {Phase-Sensitive Observation of a Spin-Orbital Mott State in Sr2IrO4},
  year     = {2009},
  number   = {5919},
  pages    = {1329–1332},
  volume   = {323},
  doi      = {10.1126/science.1167106},
  type     = {Journal Article},
  url      = {https://doi.org/10.1126/science.1167106},
}

@Article{Jackeli2009PhysicalReviewLetters,
  author  = {Jackeli, G. and Khaliullin, G.},
  journal = {Phys. Rev. Lett.},
  title   = {Mott Insulators in the Strong Spin-Orbit Coupling Limit: From Heisenberg to a Quantum Compass and Kitaev Models},
  year    = {2009},
  number  = {1},
  pages   = {017205},
  volume  = {102},
  doi     = {10.1103/PhysRevLett.102.017205},
  type    = {Journal Article},
  url     = {https://link.aps.org/doi/10.1103/PhysRevLett.102.017205},
}

@Article{Kim2008PhysicalReviewLetters,
  author  = {Kim, B. J. and Jin, Hosub and Moon, S. J. and Kim, J. Y. and Park, B. G. and Leem, C. S. and Yu, Jaejun and Noh, T. W. and Kim, C. and Oh, S. J. and Park, J. H. and Durairaj, V. and Cao, G. and Rotenberg, E.},
  journal = {Phys. Rev. Lett.},
  title   = {Novel ${J}_{\mathrm{eff}}=1/2$ Mott State Induced by Relativistic Spin-Orbit Coupling in ${\mathrm{Sr}}_{2}{\mathrm{IrO}}_{4}$},
  year    = {2008},
  number  = {7},
  pages   = {076402},
  volume  = {101},
  doi     = {10.1103/PhysRevLett.101.076402},
  type    = {Journal Article},
  url     = {https://link.aps.org/doi/10.1103/PhysRevLett.101.076402},
}

@article{zhang2024nonresonant,
  title={Nonresonant nonlinear magnonics in an antiferromagnet},
  author={Zhang, Gu-Feng and Haque, Sheikh Rubaiat Ul and Kaj, Kelson J and Chen, Xiang and Seifert, Urban FP and Zhang, Jingdi and Cremin, Kevin A and Balents, Leon and Wilson, Stephen D and Averitt, Richard D},
  journal={arXiv preprint arXiv:2411.10579},
  year={2024}
}

@article{Binder1976,
  title = {Critical properties of the two-dimensional anisotropic Heisenberg model},
  author = {Binder, K. and Landau, D. P.},
  journal = {Phys. Rev. B},
  volume = {13},
  issue = {3},
  pages = {1140--1155},
  numpages = {0},
  year = {1976},
  month = {Feb},
  publisher = {American Physical Society},
  doi = {10.1103/PhysRevB.13.1140},
  url = {https://link.aps.org/doi/10.1103/PhysRevB.13.1140}
}

@article{RevModPhys.90.015005,
  title = {Antiferromagnetic spintronics},
  author = {Baltz, V. and Manchon, A. and Tsoi, M. and Moriyama, T. and Ono, T. and Tserkovnyak, Y.},
  journal = {Rev. Mod. Phys.},
  volume = {90},
  issue = {1},
  pages = {015005},
  numpages = {57},
  year = {2018},
  month = {Feb},
  publisher = {American Physical Society},
  doi = {10.1103/RevModPhys.90.015005},
  url = {https://link.aps.org/doi/10.1103/RevModPhys.90.015005}
}

@article{nvemec2018antiferromagnetic,
  title={Antiferromagnetic opto-spintronics},
  author={N{\v{e}}mec, Petr and Fiebig, Manfred and Kampfrath, Tobias and Kimel, Alexey V},
  journal={Nat. Phys.},
  volume={14},
  number={3},
  pages={229--241},
  year={2018},
  publisher={Nature Publishing Group UK London}
}

@article{jazbinsek2019organic,
  title={Organic crystals for THz photonics},
  author={Jazbinsek, Mojca and Puc, Uros and Abina, Andreja and Zidansek, Aleksander},
  journal={Applied Sciences},
  volume={9},
  number={5},
  pages={882},
  year={2019},
  publisher={MDPI}
}

@article{Oka2012PRB,
  title = {Nonlinear doublon production in a Mott insulator: Landau-Dykhne method applied to an integrable model},
  author = {Oka, Takashi},
  journal = {Phys. Rev. B},
  volume = {86},
  issue = {7},
  pages = {075148},
  numpages = {13},
  year = {2012},
  month = {Aug},
  publisher = {American Physical Society},
  doi = {10.1103/PhysRevB.86.075148},
  url = {https://link.aps.org/doi/10.1103/PhysRevB.86.075148}
}

@article{andrei2026subgap,
  title={Subgap pumping of antiferromagnetic Mott insulators: photoexcitation mechanisms and applications},
  author={Andrei, Radu and Guo, Mingyao and Ali, Mustafa G and Kim, Hoon and Averitt, Richard D and Hsieh, David and Demler, Eugene},
  journal={Reports on Progress in Physics},
  volume={89},
  number={6},
  pages={068004},
  year={2026},
  publisher={IOP Publishing}
}

@article{Shen1966,
  title = {Interaction between Light Waves and Spin Waves},
  author = {Shen, Y. R. and Bloembergen, N.},
  journal = {Phys. Rev.},
  volume = {143},
  issue = {2},
  pages = {372--384},
  numpages = {0},
  year = {1966},
  month = {Mar},
  publisher = {American Physical Society},
  doi = {10.1103/PhysRev.143.372},
  url = {https://link.aps.org/doi/10.1103/PhysRev.143.372}
}

@article{Blank2023PRB,
  title = {Effective rectification of terahertz electromagnetic fields in a ferrimagnetic iron garnet},
  author = {Blank, T. G. H. and Mashkovich, E. A. and Grishunin, K. A. and Schippers, C. F. and Logunov, M. V. and Koopmans, B. and Zvezdin, A. K. and Kimel, A. V.},
  journal = {Phys. Rev. B},
  volume = {108},
  issue = {9},
  pages = {094439},
  numpages = {13},
  year = {2023},
  month = {Sep},
  publisher = {American Physical Society},
  doi = {10.1103/PhysRevB.108.094439},
  url = {https://link.aps.org/doi/10.1103/PhysRevB.108.094439}
}

@article{Maehrlein2017PRL,
  title = {Terahertz Sum-Frequency Excitation of a Raman-Active Phonon},
  author = {Maehrlein, Sebastian and Paarmann, Alexander and Wolf, Martin and Kampfrath, Tobias},
  journal = {Phys. Rev. Lett.},
  volume = {119},
  issue = {12},
  pages = {127402},
  numpages = {6},
  year = {2017},
  month = {Sep},
  publisher = {American Physical Society},
  doi = {10.1103/PhysRevLett.119.127402},
  url = {https://link.aps.org/doi/10.1103/PhysRevLett.119.127402}
}

@article{Subedi2021,
     author = {Alaska Subedi},
     title = {Light-control of materials via nonlinear phononics},
     journal = {Comptes Rendus. Physique},
     pages = {161--184},
     year = {2021},
     publisher = {Acad\'emie des sciences, Paris},
     volume = {22},
     number = {S2},
     doi = {10.5802/crphys.44},
     language = {en},
}

@article{nicoletti2016nonlinear,
  title={Nonlinear light--matter interaction at terahertz frequencies},
  author={Nicoletti, Daniele and Cavalleri, Andrea},
  journal={Advances in Optics and Photonics},
  volume={8},
  number={3},
  pages={401--464},
  year={2016},
  publisher={Optical Society of America}
}

@article{Gridnev2008PRB,
  title = {Phenomenological theory for coherent magnon generation through impulsive stimulated Raman scattering},
  author = {Gridnev, V. N.},
  journal = {Phys. Rev. B},
  volume = {77},
  issue = {9},
  pages = {094426},
  numpages = {7},
  year = {2008},
  month = {Mar},
  publisher = {American Physical Society},
  doi = {10.1103/PhysRevB.77.094426},
  url = {https://link.aps.org/doi/10.1103/PhysRevB.77.094426}
}

@article{Crawford1994,
  title = {Structural and magnetic studies of ${\mathrm{Sr}}_{2}$${\mathrm{IrO}}_{4}$},
  author = {Crawford, M. K. and Subramanian, M. A. and Harlow, R. L. and Fernandez-Baca, J. A. and Wang, Z. R. and Johnston, D. C.},
  journal = {Phys. Rev. B},
  volume = {49},
  issue = {13},
  pages = {9198--9201},
  numpages = {0},
  year = {1994},
  month = {Apr},
  publisher = {American Physical Society},
  doi = {10.1103/PhysRevB.49.9198},
  url = {https://link.aps.org/doi/10.1103/PhysRevB.49.9198}
}

@article{de2022decoupling,
  title={Decoupling of static and dynamic criticality in a driven Mott insulator},
  author={de la Torre, Alberto and Seyler, Kyle L and Buchhold, Michael and Baum, Yuval and Zhang, Gufeng and Laurita, Nicholas J and Harter, John W and Zhao, Liuyan and Phinney, Isabelle and Chen, Xiang and others},
  journal={Commun. Phys.},
  volume={5},
  number={1},
  pages={35},
  year={2022},
  publisher={Nature Publishing Group UK London}
}

@article{zhang2023generation,
  title={Generation of third-harmonic spin oscillation from strong spin precession induced by terahertz magnetic near fields},
  author={Zhang, Zhenya and Sekiguchi, Fumiya and Moriyama, Takahiro and Furuya, Shunsuke C and Sato, Masahiro and Satoh, Takuya and Mukai, Yu and Tanaka, Koichiro and Yamamoto, Takafumi and Kageyama, Hiroshi and others},
  journal={Nat. Commun.},
  volume={14},
  number={1},
  pages={1795},
  year={2023},
  publisher={Nature Publishing Group UK London}
}

@article{zhang2025spin,
  title={Spin switching in Sm0. 7Er0. 3FeO3 triggered by terahertz magnetic-field pulses},
  author={Zhang, Zhenya and Kanega, Minoru and Maruyama, Kei and Kurihara, Takayuki and Nakajima, Makoto and Tachizaki, Takehiro and Sato, Masahiro and Kanemitsu, Yoshihiko and Hirori, Hideki},
  journal={Nat. Mater.},
  volume={24},
  number={2},
  pages={219--225},
  year={2025},
  publisher={Nature Publishing Group UK London}
}

@article{li2016strong,
  title={Strong lattice correlation of non-equilibrium quasiparticles in a pseudospin-1/2 Mott insulator Sr2IrO4},
  author={Li, Yuelin and Schaller, Richard D and Zhu, Mengze and Walko, Donald A and Kim, Jungho and Ke, Xianglin and Miao, Ludi and Mao, ZQ},
  journal={Sci. Rep.},
  volume={6},
  number={1},
  pages={19302},
  year={2016},
  publisher={Nature Publishing Group UK London}
}
\bibliographystyle{apsrev4-2}
\end{document}